\documentclass[aps,prd,showpacs,floats,letterpaper,floatfix,
groupedaddress,superscriptaddress
,nofootinbib
,eqsecnum
,twocolumn
,longbibliography
]{revtex4-1}
\usepackage{amsmath}
\usepackage{amsfonts}
\usepackage{bm}
\usepackage{color}
\usepackage{graphicx}
  \newcommand{\mnras}{Mon. Not. R. Astron. Soc.}
\newcommand{\cqg}{Class. Quantum Gravity}

   \newcommand{\araa}{Ann. Rev. Astron. Astrophys.}

\def\v1v2{{\bf v}_1 \cdot {\bf v}_2}
\def\bx{\bm{x}}
\allowdisplaybreaks
\begin{document}

\title{Higher-order effects in the dynamics of hierarchical triple systems. IV.  Quadrupole-post-Newtonian Cross Terms}

\author{
Clifford M.~Will} \email{cmw@phys.ufl.edu}
\affiliation{Department of Physics, University of Florida, Gainesville, Florida 32611, USA}
\affiliation{GReCO, Institut d'Astrophysique de Paris, CNRS,\\ 
Sorbonne Universit\'e, 98 bis Boulevard Arago, 75014 Paris, France}

\date{\today}

\begin{abstract}
We analyze the effects of general relativity (GR) on the secular dynamics of hierarchical triple systems beyond the basic effects of the two-body post-Newtonian (PN) pericenter advances experienced by the inner and outer orbits.  This involves taking into account relativistic {\em three-body} terms in the post-Newtonian equations of motion. These terms have been called ``cross terms'', because they combine post-Newtonian corrections associated with each binary orbit with the Newtonian multipolar corrections obtained by expanding the equations of motion in powers of the ratio of the two semimajor axes. We then apply the ``two-timescale'' method to the Lagrange planetary equations for the evolution of osculating orbit elements of the inner and outer orbits, in which each osculating element is split into an orbit-averaged part that evolves on the long perturbative timescale and an ``average-free'' part that is oscillatory on the orbital timescales.  At first order in perturbation theory, each orbit element is assigned its zeroth order average value, and the equations are averaged over the orbital timescales to obtain the secular change in each averaged orbit element over the perturbative timescale.  This leads to the familiar post-Newtonian pericenter advances of the two orbits, the Newtonian multipolar secular variations in the elements (resulting famously in the Kozai-Lidov oscillations), plus the orbit average of the cross-terms in the equations of motion.  However, to complete the calculation of cross-term effects, we must also go to second order in perturbation theory, in which the periodic, purely post-Newtonian variations in the elements are plugged into the multipolar terms, and the periodic multipolar variations in the elements are plugged into the PN terms, and the orbit averages carried out again.   We must also include PN and multipolar effects on the relation between time (which defines the averages) and the orbital phases in which the orbital equations are expressed.   Combining these various contributions leads to five distinct cross-term effects, each with a different amplitude dependent on the masses of the bodies and on the semimajor axes of the two orbits.  This paper is intended as a corrective to a 2014 publication \cite{2014PhRvD..89d4043W}, which used a crude (and rather flawed) method for incorporating the PN cross-term effects.  We compare our results with those of recent publications on this topic, and also discuss the implications of these five contributions for the perihelion advance of Mercury.
   
\end{abstract}

\maketitle

\section{Introduction and summary}
\label{sec:intro}

This is the fourth in a series of papers that address the dynamics of hierarchical triple systems, stellar systems in which two bodies orbit each other in the presence of a distant third body.  This continues to be an active area of research, with applications in exoplanet science, evolution of stars and stellar clusters, solar system and planetary science, and gravitational-wave astronomy. 

There is a wide range of
approaches to this problem  (for reviews see \cite{2016ARA&A..54..441N,2013degn.book.....M,2006tbp..book.....V,2008LNP...760...59M,1999ssd..book.....M}).   Ours has been to adopt the Lagrange planetary equations (LPE) to describe the evolution of the ``osculating orbit elements'' of the  pair of effective orbits that describe the three-body system in a basis of coordinates centered on the system's center of mass.  One is the relative orbit between the bodies of the inner binary and the other is the relative orbit between the outer body and the center of mass of the inner binary.  The LPE result, in fact, from an exact change of variables from Newton's equations in terms of $\bm x$ and $\bm v$ of each orbit to an equivalent and exact set of equations for the six osculating orbit elements of each orbit.  In a selected basis of coordinates, the elements themselves can be derived {\em algebraically} from $\bm x$ and $\bm v$ (see Sec.\ 3.3 of \cite{PW2014}, for example).  For a purely Keplerian two-body orbit, the elements are constant in time.

A hierarchical triple is one in which the inner binary and the third body are sufficiently well separated that the added gravitational fields induce small perturbations on the Keplerian motion of the inner and outer orbits.  The perturbations will induce small variations of the orbit elements that occur on two basic timescales: the two orbital periods, and a longer, perturbative timescale associated with the slow secular evolution of the elements (the advance of the perihelion of Mercury being a leading example of the latter).  To treat these two kinds of evolution, we adopt the ``two-timescale'' approach from applied mathematics \cite{1978amms.book.....B,2004PhRvD..69j4021M}.  In our implementation, we split each orbit element into an ``average part'', that is, a part averaged over both orbital periods, and a perturbative, oscillatory ``average-free'' part, and then obtain an equation for the long-timescale evolution of the average part of each element, and an equation for the average-free part of each element.  This method naturally lends itself to going to higher orders in perturbation theory, basically by plugging the solution (average plus average-free part) for each orbit element back into the LPE and repeating the procedure.  We used this method to study the secular evolution of relativistic compact binary systems to high orders in a post-Newtonian (PN) expansion  \cite{2017PhRvD..95f4003W,2019CQGra..36k5001T,2021PhRvD.104j4023T,2019CQGra..36s5013W}.

Turning to hierarchical triple systems in Newtonian gravity, in Paper I \cite{2021PhRvD.103f3003W}, we carried out this procedure to second order in perturbation theory, and obtained the leading second-order ``quadrupole-quadrupole'' contributions to the evolution of the average orbit elements of the inner orbit.  We studied the astrophysical consequences of these effects, particularly for systems where the third mass is much larger than the binary mass. High outer mass systems are of interest because the quadrupole perturbations for inner orbit elements have amplitudes proportional to $(m_3/m)\epsilon^3$, where $m_3$ and $m$ are the masses of the outer body and inner binary, respectively, and $\epsilon = a/A$, where $a$ and $A$ are the inner and outer semimajor axes, and therefore quadrupole-squared perturbations should have amplitudes $(m_3/m)^2 \epsilon^6$ (for technical reasons related to the orbit averaging process, the actual amplitudes were larger, proportional to  $(m_3/m)^{2} (1+m_3/m)^{-1/2} \epsilon^{9/2}$). In contrast, the sequence of first-order perturbations at various orders in a multipole expansion are proportional to $m_3/m$.  As a result, we found negligible effects of quadrupole-squared terms on systems with low-mass third bodies, such as ``hot-Jupiters'' orbiting a solar mass star, perturbed by a distant low-mass brown dwarf \cite{2011Natur.473..187N,2013MNRAS.431.2155N}, while for systems such as a stellar-mass binary orbiting a supermassive black hole, the quadrupole-squared terms suppressed orbital flips that were induced by first-order perturbations at octupole order (Fig.\ 5 of Paper I). 

In Paper II \cite{2024PhRvD.110h3022C}, we completed the procedure, obtaining the first-order perturbative terms through ``dotriacontapole'' order in a multipole expansion of the perturbing fields, corresponding to effects at order $(m_3/m)\epsilon^6$, along with an array of second-order effects with dependences $\epsilon^{9/2}$, $\epsilon^5$, $\epsilon^{11/2}$ and $\epsilon^6$.  While in Paper I, we focused only on the inner orbit, in Paper II, we obtained equations for both the inner and outer orbit elements.  For simplicity, we denoted these second-order and dotriacontapole effects by the inelegant acronym SOD.  We made available the complete set of evolution equations for inner and outer orbits at the public site  \url{github.com/landenconway/Three-Body-Secular-Equations} \cite{ConwayData}.  In Paper III \cite{2025PhRvD.111h3052C}, we discussed some of the astrophysical implications of these higher order terms, as well as the consistency of the results with those from direct numerical integrations of the Newtonian three-body equations of motion.

 This paper is devoted to incorporating general relativistic effects at first post-Newtonian order into the evolution of hierarchical triples.   At the most basic level, relativistic two-body interactions lead to a secular advance of the pericenter of both the inner and the outer orbits (the other orbital elements, semimajor axis, eccentricity, inclination and angle of nodes experience no secular effects).   For the inner orbit, for example, it adds a relentless monotonic drift to the non-monotonic pericenter advance produced by quadrupole interactions, and if the drift is fast enough, it can suppress the famous Kozai-Lidov oscillations of the inner eccentricity and inclination
 \cite{1997Natur.386..254H} (see also
 \cite{2002ApJ...578..775B,2002ApJ...576..894M,2007ApJ...669.1298F,2015MNRAS.447..747L}).  If the drift is even faster, it can actually re-excite resonant oscillations 
\cite{2000ApJ...535..385F,2013ApJ...773..187N}.

Our goal is to explore the next level of 1PN corrections, the so-called PN cross terms, first discussed in 
\cite{2013ApJ...773..187N,2014PhRvD..89d4043W}, and subsequently analyzed in a number of publications 
\cite{2014CQGra..31x4001W,2020PhRvD.102f4033L,2023PhRvD.107d4011K,2021PhRvD.104b4016K,2025arXiv250108377J,2026arXiv260936990A,2026arXiv261014505A}.
 They arise from the full, 1PN accurate $N$-body equations of motion, often called the EIH (Einstein, Infeld and Hoffmann) equations \cite{EIH},
although they were actually derived 20 years earlier by Lorentz and Droste \cite{LorentzDroste} (see Eq.\ (9.127) of \cite{PW2014}).  Here we consider $N=3$.  Note that for binary systems ($N=2$) such cross terms do not occur.  They can be regarded heuristically as resulting from the modification of the Newtonian gravitational interaction between the third body and the inner binary caused by the curved spacetime generated by the binary, and from the modification of the Newtonian interaction between the two bodies of the inner binary caused by the curved spacetime generated by the third body.  There are also effects resulting from the fact that, in general relativity, mass currents and kinetic energy also generate gravity; an example is the interaction of the moving inner bodies with the ``gravito-magnetic'' field of the moving outer body.  The ultimate goal is to obtain equations for the long timescale, or ``secular'' evolution of the orbit elements that describe the inner and outer orbits, after the variations in the elements on the shorter orbital timescales have been averaged out in a suitable manner.  In addition to the direct cross terms in the equations of motion, we must also account for the second-order ``feedback'' of periodic variations in the orbit elements induced the PN perturbation on the perturbations induced by the third body (and vice versa) before averaging over the orbital timescales.

We endeavored to carry out this program in our 2014 publication \cite{2014PhRvD..89d4043W} under the assumptions that the outer mass was small compared to that of the inner binary, and that the outer orbit was circular (to lowest order).  Unfortunately, the method we adopted to analyze the feedback effects in the equations for the orbit elements was primitive and deeply flawed.  How flawed was vividly demonstrated by terms in the secular evolution of the orbit elements that were not invariant under time reversal, in direct violation of the underlying EIH equations of motion (see Eqs.\ (4.14) of \cite{2014PhRvD..89d4043W} and the erratum \cite{2015PhRvD..91b9902W}).   Gravitational-radiation reaction terms violate time-reversal invariance, of course, but they occur at 2.5PN order, far beyond the 1PN order at which we were working.   

Subsequently we adopted the two timescale method as being  more clearly defined and more self-consistent, albeit subject to its own caveats and assumptions.

The rest of this paper provides details.  For simplicity, we shall focus on the evolution of orbit elements of the inner binary only.  In Sec. \ref{sec:PN-EOM}, we display the equations of motion for the inner binary obtained by expanding the EIH equations in powers of the ratio $r/R$ of the two orbital separations.  For the outer binary, we display the Newtonian quadrupole terms and the pure 1PN binary terms.   In Sec.\ \ref{sec:triples} we review the Lagrange Planetary Equations for calculating the time evolution of orbital elements and give a brief summary of the two timescale approach for obtaining the secular evolution of the elements, concluding with a ready-to-use set of equations for that purpose.   In Sec.\ \ref{sec:expectations}, we give a qualitative discussion of the types of cross-term effects that are expected, leaving the detailed formulae to be displayed in Appendix \ref{app:results}.  Section \ref{sec:discussion} presents a discussion of the results, including comparisons where possible with other work on this topic, as well as their implications for the perihelion advance of Mercury.

\section{Post-Newtonian equations of motion for hierarchical triple systems}
\label{sec:PN-EOM}

\begin{figure}[t]
\begin{center}

\includegraphics[width=3.2in]{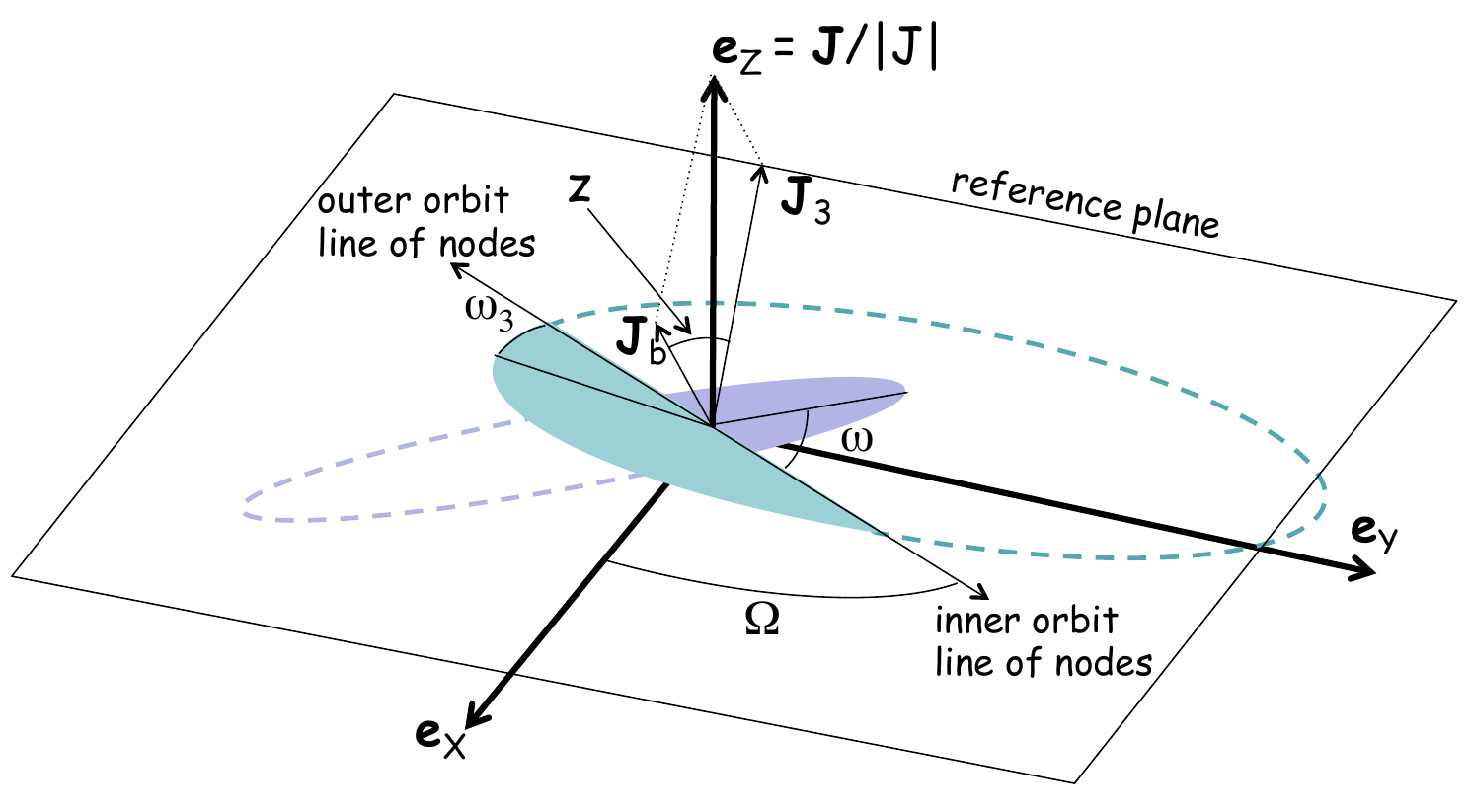}

\caption{Orientation of inner and outer orbits. (Color figures in online version.)
\label{fig:orbits} }
\end{center}
\end{figure}

Our starting point is the 1PN, N-body equations of motion of general relativity (see, for example, Eq.\ (9.127) of \cite{PW2014}), truncated to $N=3$.   We consider a hierarchical three-body system illustrated in Fig.\ \ref{fig:orbits}, with bodies 1 and 2 comprising the ``inner'' binary, and with body 3 taken to be the ``outer'' perturbing body.  The orbital separation of the inner binary is assumed to be small compared to that of the outer binary.  We define $m \equiv m_1 + m_2$, $M \equiv m + m_3$, $\eta \equiv m_1m_2/m^2$ (with the convention that $m_1 \le m_2$), $\Delta \equiv (m_2 - m_1)/m$, $\eta_3 \equiv m_3 m/M^2$, $\alpha \equiv m_3/m$ and $
\alpha_3 \equiv m_3/M = \alpha/(1+\alpha)$.    Here the masses denote the total mass-energy of each body, as defined by Eq.\ (9.126) of \cite{PW2014}.  
We define the  inner binary separation vector ${\bm x} \equiv {\bm x}_1 - {\bm x}_2$, and the outer binary separation vector ${\bm X} \equiv {\bm x}_3 - {\bm x}_{\rm cm}$, where ${\bm x}_{\rm cm} \equiv (m_1{\bm x}_1 + m_2{\bm x}_2)/m$ is the Newtonian center of mass of the inner binary.   We also define the two orbital distances 
$r \equiv |{\bm x}|$ and $R \equiv |{\bm X}|$.  Note that we do {\em not} restrict the relative sizes of $m$ and $m_3$.

Expanding the equations of motion is somewhat delicate because there are three small parameters in the problem, the hierarchy parameter $\epsilon \sim r/R$, and the post-Newtonian parameters of the inner and outer binaries, $\delta_1 \sim Gm/rc^2$ and $\delta_2 \sim GM/Rc^2$, respectively.   In dimensionless terms, quadrupolar perturbations of the inner orbit are of order $(m_3/m) (r/R)^3$, while PN perturbations are of order $\delta_1$ and $\delta_2$.  We will also encounter PN corrections of order $(\delta_1 \delta_2)^{1/2}$, arising from PN terms involving products of  $\bm{v}$ and  $\bm{V}$, where $\bm v$ and $\bm V$ are the inner and outer orbital velocities, respectively.   Expanding the three-body EIH equations of motion in powers of $r/R$, keeping terms that scale as products of the quadrupolar perturbation with each of these three PN factors (relative to the Newtonian acceleration), we obtain
\begin{align}
{\bm a} &= - \frac{Gm n^j}{r^2} + {\bm a}_Q + {\bm a}_{\rm PN} +  {\bm a}_{\rm Cross} \,,
\nonumber \\
{\bm A} &= - \frac{GM N^j}{R^2} + {\bm A}_Q + {\bm A}_{\rm PN} +  {\bm A}_{\rm Cross} \,,
\end{align}
where
\begin{widetext}
\begin{align}
 {a}^j_Q &= - \frac{Gm_3 r}{R^3} \left (n^j - 3 N^j N_n \right ) \,,
 \nonumber \\
 {A}^j_Q &=  \frac{3}{2} \frac{GM\eta r^2}{R^4}  \left ( 5 N^j N_n^2 - 2 n^j N_n - N^j  \right ) \,,
 \nonumber \\
 a^j_{\rm PN} &= \frac{Gm }{r^2 c^2}\left
  \{ n^j \left [ (4+2 \eta) \frac{Gm}{r} -(1+ 3\eta) v^2 +\tfrac{3}{2} \eta \dot{r}^2 \right ]
 + (4-2\eta) \dot{r} v^j \right \} \,,
 \nonumber \\
 A^j_{\rm PN} &= \frac{GM}{R^2 c^2}\left \{ N^j  \left [ (4+2 \eta_3) \frac{GM}{R} -(1+ 3\eta_3) V^2 +\tfrac{3}{2} \eta_3 \dot{R}^2 \right ] + (4-2\eta_3)\dot{R} V^j \right \} \,,
 \label{eq:EOM1}
\end{align}
where $\bm{a} \equiv d^2\bx/dt^2$, $\bm{A} \equiv d^2\bm{X}/dt^2$, $\bm{n} \equiv \bx/r$, $\bm{N} \equiv \bm{X}/R$, $N_n \equiv \bm{N} \cdot \bm{n}$, and $G$ and $c$ are Newton's constant and the speed of light.  We also define $\dot{r} \equiv dr/dt$, $\dot{R} \equiv dR/dt$,  $v_N \equiv {\bm v} \cdot {\bm N}$, $V_n \equiv  {\bm V} \cdot {\bm n}$ and $V_v \equiv {\bm V} \cdot {\bm v}$.

The cross terms are given by
\begin{align}
a^j_{\rm Cross} &= \sum_{q=1}^9 a^j_{Cq}  \,, \quad A^j_{\rm Cross} = \sum_{q=1}^7 A^j_{Cq} \,,
\end{align}
where 
\begin{align}
a^j_{C1} &= - \frac{Gm_3 \Delta}{r^2 c^2} (1-\alpha_3) (2 n^j V_v +v^j V_n ) \,,
\nonumber \\
a^j_{C2} &= \frac{Gm_3 n^j}{r^2 c^2} \left [ \frac{5Gm}{R}+ \eta_3 \left ( V^2 + \tfrac{3}{2} V_n^2 \right ) \right ] \,,
\nonumber \\
a^j_{C3} &= -\frac{Gm_3 \Delta}{R^2 c^2} \left[ \frac{Gm}{2r} (N^j - 9 n^j N_n)+4v^j v_N - v^2 N^j \right ] \,,
\nonumber \\
a^j_{C4} &= \frac{Gm_3}{R^2 c^2} \left [ 4V^j v_N +(3+\alpha_3)v^j \dot{R} - (4-2\alpha_3) N^j V_v \right ] \,,
\nonumber \\
a^j_{C5} &= \frac{G^2 m_3 m}{R^3 c^2} \left [ (4-\eta)(n^j - 3 N^jN_n ) 
 - \tfrac{1}{2} (4-13\eta) n^j (1-3N_n^2) \right ] \,,
 \nonumber \\
a^j_{C6} &= \frac{Gm_3 r}{R^3 c^2} (1-3\eta) \left [ 4 v^j \dot{r} - n^j v^2 - 12N_n v_N  v^j 
+ 3v^2 N_n N^j \right ] \,, 
\nonumber \\
a^j_{C7} &= - \frac{Gm_3 r  \Delta}{R^3 c^2} \left [ (3+\alpha_3) v^j ( V_n - 3 \dot{R} N_n)
    - (4-2\alpha_3) V_v (n^j - 3 N^j N_n) +4V^j (\dot{r} - 3v_N N_n) \right ] \,,
\nonumber \\
a^j_{C8} &= -\frac{Gm_3 r}{R^3 c^2} \left [ (2-\alpha_3^2) V^2(n^j - 3 N^j N_n) - \tfrac{3}{2} (1-\alpha_3)^2 \dot{R}^2 (n^j - 5 N^j N_n) -3 (1-\alpha_3)^2 \dot{R} V_n N^j 
\right .
\nonumber \\
&\left .
\qquad
- (3+\alpha_3) V^j (V_n - 3\dot{R} N_n ) \right ] \,,
\nonumber \\
a^j_{C9} &= \frac{G^2 m_3 M r}{2 R^4 c^2} \left [ (3+5\alpha_3) n^j - (15+17\alpha_3) N_n N^j \right ] \,.
\label{eq:EOMcross}
\end{align}
The next term in the expansion of $\bm{a}$ is of order $GM^2 r \Delta \eta_3/R^4 c^2 \sim (Gm/r^2) (m_3/m) \Delta (r/R)^4 \delta_1$, which corresponds roughly to a PN-octupole cross term.  We ignore this and subsequent terms in the expansion.  As we are interested only in the effects of PN cross terms on the inner orbit, we will not display the expansion of $\bm A_{\rm Cross}$.

These equations admit a conserved total angular momentum to 1PN order, given by 
\begin{align}
{\bm J}_T & = {\bm J}_b + {\bm J}_3 + \frac{1}{c^2} {\bm J}_C \,,
\end{align}
where $\bm{J}_b$ and $\bm{J}_3$ are the inner and outer orbit angular momenta, corrected by a 1PN factor, 
\begin{align}
 {\bm J}_b = \eta m {\bm x} \times {\bm v} \left [ 1 + \frac{1}{c^2} \left ( \tfrac{1}{2}(1-3\eta) v^2 + (3+\eta) \frac{Gm}{r} \right ) \right ] \,,
 \nonumber \\
{\bm J}_3 = \eta_3 M {\bm X} \times {\bm V} \left [ 1 + \frac{1}{c^2} \left ( \tfrac{1}{2}(1-3\eta_3) V^2 + (3+\eta_3) \frac{GM}{R} \right ) \right ] \,, 
\label{eq:JbJ3}
\end{align}
and where ${\bm J}_C$ is a sum of PN cross terms, each involving both inner and outer orbit variables, and with scales ranging from $R/r^{3/2}$ to $r^{5/2}/R^3$.  One such term is $\tfrac{1}{2} \eta_3 
\eta M \Delta [ ({\bx} \times \bm{V}) (v^2 - Gm/r) + 2 ( {\bx} \times \bm{v}) V_v ]$.

They also admit a conserved total energy, given to 1PN order by
\begin{align}
E_T &= E_b + E_3 + \frac{1}{c^2} E_C \,,
\end{align}
where
\begin{align}
E_b & = \frac{1}{2} \mu v^2 - \frac{G \mu m}{r} + \frac{3}{8c^2} \mu (1-3\eta) v^4
+ \frac{ G \mu m}{2rc^2} \left [ (3+\eta) v^2 + \frac{Gm}{r} + \eta \dot{r}^2 \right ] \,,
\nonumber \\
E_3 & = \frac{1}{2} \mu_3 V^2 - \frac{G \mu_3 M}{R} + \frac{3}{8c^2} \mu_3 (1-3\eta_3) V^4
+ \frac{ G \mu_3 M}{2Rc^2} \left [ (3+\eta_3) V^2 + \frac{GM}{R} + \eta_3 \dot{R}^2 \right ] \,,
\end{align}
where $\mu = m \eta$ and $\mu_3 = M\eta_3$, and where $E_C$ is a sum of PN cross terms with scales ranging from $r^{-3/2} R^{-1/2}$ to $r^2/R^3$.  An example is $\tfrac{1}{2} \mu_3 \eta \Delta [V_v (3v^2 - Gm/r) - Gm \dot{r}V_n/r ]$.

\end{widetext}

\section{Secular evolution of hierarchical triples}
\label{sec:triples}

\subsection{Lagrange planetary equations}
\label{sec:LPE}

We define the osculating orbit elements of the inner and outer orbits in the standard manner: for the inner orbit, we have the orbit elements $p$, $e$, $\omega$, $\Omega$ and $\iota$, with the definitions
\begin{eqnarray}
r &\equiv& p/(1+e \cos f) \,,
\nonumber \\
{\bm x} &\equiv& r {\bm n} \,,
\nonumber \\
{\bm n} &\equiv& \left [ \cos \Omega \cos(\omega + f) - \cos \iota \sin \Omega \sin (\omega + f) \right ] {\bm e}_X 
\nonumber \\
&&
 + \left [ \sin \Omega \cos (\omega + f) + \cos \iota \cos \Omega \sin(\omega + f) \right ]{\bm e}_Y
\nonumber \\
&&
+ \sin \iota \sin(\omega + f) {\bm e}_Z \,,
\nonumber \\
{\bm \lambda} &\equiv& d{\bm n}/df \,, \quad \hat{\bm h}={\bm n} \times {\bm \lambda} \,,
\nonumber \\
{\bm h} &\equiv& {\bm x} \times {\bm v} \equiv \sqrt{Gmp} \, \bm{\hat{h}} \,,
\label{eq2:keplerorbit1}
\end{eqnarray}
where (${\bm e}_X,\,{\bm e}_Y ,\,{\bm e}_Z$) define a reference basis, with ${\bm e}_Z$ aligned along the total angular momentum of the system, and with the osculating ascending node of the inner orbit oriented at an angle $\Omega$ from the $X$-axis.  From the given definitions, we infer that ${\bm v} = \dot{r} {\bm n} + (h/r) {\bm \lambda}$ and $\dot{r} = (he/p) \sin f$.  We recall that each orbit element can be defined algebraically in terms of the instantaneous values of $\bm x$ and $\bm v$, for example, $\cos i = ({\bm x} \times {\bm v}) \cdot {\bm e}_Z /|{\bm x} \times {\bm v}|$.

The outer orbit is defined in the same manner, with orbit elements $P$, $E$, $\omega_3$, $\Omega_3$, and $\iota_3$ replacing $p$, $e$, $\omega$, $\Omega$ and $\iota$; $\bm{\Lambda}$ and $\bm{H}$ replacing $\bm{\lambda}$ and $\bm{h}$; and $F$ replacing $f$.  
The semimajor axes of the two orbits are defined by $a \equiv p/(1-e^2)$ and $A \equiv P/(1-E^2)$.

For hierarchical triples in pure Newtonian theory, and to all orders in a multipole expansion of the perturbing potentials, it is well known that
\begin{eqnarray}
\Omega_3 &=& \Omega + \pi \,,
\quad
J_b^N \sin \iota =  J_3^N \sin \iota_3 \,,
\end{eqnarray}
where $J_b^N =  m \eta \sqrt{Gmp}$ and $J_3^N = M\eta_3 \sqrt{GMP}$, and, using the exact Newtonian Lagrange planetary equations, that these relations hold for all time.   Defining
\begin{align}
\beta &\equiv  \frac{\sin \iota_3}{\sin \iota} \,,
\qquad
z \equiv \iota + \iota_3 \,,
\label{eq2:betaz}
\end{align}
we obtain the relations
\begin{equation}
\cot \iota = \frac{\beta + \cos z}{\sin z} \,,  \qquad \cot \iota_3 = \frac{\beta^{-1} + \cos z}{\sin z} \,,
\label{eq2:inclinations}
\end{equation}
with $\beta = J_b^N/J_3^N$.  

However because of the cross term contributions ${\bm J}_C$, these relations no longer hold exactly.  Since $\bm{J}_T$ points in the $Z$ direction, then
\begin{align}
J_{TX}  &= 0 
\nonumber \\
&= J_b^N \zeta_{b} \sin \iota \sin \Omega +J_3^N \zeta_{3} \sin \iota_3 \sin \Omega_3 + \frac{J_{CX}}{c^2} \,,
\nonumber \\ 
J_{TY} &= 0 
\nonumber \\
&=- J_b^N \zeta_{b} \sin \iota \cos \Omega -J_3^N \zeta_{3} \sin \iota_3 \cos \Omega_3 + \frac{J_{CY}}{c^2} \,,
\end{align}
where $\zeta_b$ and $\zeta_3$ are the multiplicative factors within square brackets in Eqs.\ (\ref{eq:JbJ3}). It is then simple to show that, to 1PN order
\begin{equation}
\sin (\Omega - \Omega_3) = \frac{1}{c^2 J_b \sin \iota} \left ( (J_{C})_X \cos \Omega_3 + (J_{C})_Y \sin \Omega_3 \right ) \,,
\end{equation}
and
\begin{equation}
\beta = \frac{J_b^N}{J_3^N} \frac{\zeta_b}{\zeta_3} + \frac{\left (J_{C} \right )_{X} \sin \Omega - \left (J_{C} \right )_{Y}  \cos \Omega}{c^2 J_3 \sin \iota} \,.
\label{eq:beta}
\end{equation}
Because of the PN cross terms, we have the curious conceptual situation in which the osculating orbits can no longer be exactly described as lying on two orbital planes, intersecting along a single straight line of nodes, and in fact there is no way to identify unique surfaces that could serve as orbital planes in the osculating element context.  Luckily, the PN cross terms are small perturbations, so the Newtonian identification of orbital planes is a good enough approximation for our purposes.

We now define the perturbing accelerations $\delta {\bm a} \equiv \bm{a} + Gm{\bm n}/r^2$ and $\delta {\bm A} \equiv \bm{A} + GM{\bm N}/R^2$,
and from them the radial, cross-track and out-of-plane components 
${\cal R} \equiv {\bm n} \cdot \delta {\bm a}$,
 ${\cal S} \equiv {\bm \lambda} \cdot \delta {\bm a}$ and
 ${\cal W} \equiv \bm{\hat{h}} \cdot \delta {\bm a}$, together with their counterparts for the outer orbit,
and we write down the Lagrange planetary equations for the evolution of the orbit elements,
\begin{eqnarray}
\frac{dp}{dt} &=& 2 \sqrt{\frac{p^3}{Gm}}\, \frac{{\cal S}}{1+e \cos f} \,,
\nonumber \\
\frac{de}{dt} &=& \sqrt{\frac{p}{Gm}} \left [ \sin f \, {\cal R} + \frac{2\cos f + e +e\cos^2 f}{1+ e\cos f} {\cal S} \right ]\,,
\nonumber \\
\frac{d\varpi}{dt} &=& \frac{1}{e}\sqrt{\frac{p}{Gm}} \left [ -\cos f \, {\cal R} + \frac{2 + e\cos f}{1+ e\cos f}\sin f {\cal S} 
\right ] \,,
\nonumber \\
\frac{d\iota}{dt} &=& \sqrt{\frac{p}{Gm}}\, \frac{\cos (\omega +f)}{1+ e\cos f} {\cal W} \,,
\nonumber \\
 \frac{d\Omega}{dt} &=& \sqrt{\frac{p}{Gm}} \,\frac{\sin (\omega +f)}{1+ e\cos f} \frac{\cal W}{\sin \iota}\,.
\label{eq2:lagrange}
\end{eqnarray}
The auxiliary variable $\varpi$ is defined such that the change in pericenter angle is given by $\dot{\omega} = \dot{\varpi} -  \dot{\Omega} \cos \iota$.  Note that $\varpi$ itself is not an orbit element, as its defining equation is not integrable, thus only $\dot{\varpi}$ is meaningful.  These are augmented by a ``sixth'' planetary equation that relates $f$ to time via
\begin{align}
\frac{df}{dt} 
&= \left (\frac{df}{dt} \right )_K - \frac{d\varpi}{dt}\,, \quad
\frac{dF}{dt} 
= \left (\frac{dF}{dt} \right )_K - \frac{d\varpi_3}{dt} \,,
\label{eq:dfdt}
\end{align}
where $(df/dt)_K = (Gm/p^3)^{1/2} (1+e \cos f)^2$ denotes the Keplerian expression, with an analogous expression for $(dF/dt)_K$.    
The LPE for the outer binary take the form of Eqs.\ (\ref{eq2:lagrange}) and (\ref{eq:dfdt}), with suitable replacements of all the relevant variables.

For purely technical reasons, we will actually use the ``eccentric anomaly'' $u$ to describe the inner orbit, rather than the true anomaly $f$.  This allows us to reduce the number of integrals to be evaluated involving negative powers of $(1+ e \cos f)$.  In terms of $u$, we have 
\begin{align}
r &=a (1-e \cos u) \,, \quad
\tan \frac{1}{2} f = \sqrt{\frac{1+e}{1-e}} \tan \frac{1}{2} u \,.
\label{eq:radiusu}
\end{align}
The relationship between $u$ and time $t$ is given by
\begin{align}
\frac{du}{dt} & = \left (\frac{du}{dt} \right )_K
 - \frac{1-e\cos u}{\sqrt{1-e^2}} \frac{d\varpi}{dt} - \frac{\sin u}{1-e^2} \frac{de}{dt} \,,
 \label{eq:dudt1}
\end{align}
where
\begin{equation}
\left (\frac{du}{dt} \right )_K =\sqrt{\frac{Gm}{a^3}} (1-e \cos u)^{-1}  \,.
 \label{eq:dudtK}
\end{equation}

\subsection{Brief review of the two-timescale method}
\label{sec:twotimescalereview}

Here we give a lightning review of the two-timescale method; a brief summary can be found in Appendix A of  \cite{2021PhRvD.103f3003W}; see also \cite{1978amms.book.....B,1990PhRvD..42.1123L,2004PhRvD..69j4021M,2008PhRvD..78f4028H,2017PhRvD..95f4003W}.

Each planetary equation can be written in the generic form
\begin{align}
\frac{dX_\alpha(t)}{dt} &= \varepsilon Q_\alpha (X_\beta(t),t)  \,,
\end{align}
where the $Q_\alpha$ denote the right-hand sides of the Lagrange planetary equations, $\varepsilon$ is a small parameter that characterizes the perturbation.  The solutions will have pieces that vary on a long, secular timescale, of order $1/\varepsilon$ times the orbital timescales, plus periodic pieces that vary on the orbital timescales.  By defining the long-timescale variable $\theta = \varepsilon t$, treating the two variables as independent, and splitting each element into an average part $\tilde{X}_\alpha$ and an ``average-free'' part $Y_\alpha$, 
\begin{equation}
X_\alpha (\theta,t) \equiv \tilde{X}_\alpha (\theta) + \varepsilon Y_\alpha (\tilde{X}_\beta (\theta), t), 
\end{equation}
we can separate each equation into one for the secular evolution of $\tilde{X}_\alpha$ and one for the periodic evolution of $Y_\alpha$, given by
\begin{subequations}
\begin{align}
\frac{d\tilde{X}_\alpha}{d\theta} &= \langle Q_\alpha (\tilde{X}_\beta + \varepsilon Y_\beta, t) \rangle \,,
\label{eq2:aveq}\\
\frac{\partial Y_\alpha}{\partial t} &= {\cal AF} \left (Q_\alpha (\tilde{X}_\beta + \varepsilon Y_\beta, t) \right )  - \varepsilon \frac{\partial Y_\alpha}{\partial \tilde{X}_\gamma} \frac{d\tilde{X}_\gamma}{d\theta} \,,
\label{eq2:avfreeeq}
\end{align}
\label{eq2:maineq}
\end{subequations}
where the average ($\langle \, \rangle$) and average-free ($\cal{AF}$) parts of a function $A$ are defined by
\begin{align}
\langle A \rangle &\equiv \frac{1}{T} \int_0^{T} A(\theta,t) dt \,,
\nonumber \\
 {\cal AF}(A) &\equiv  A(\theta,t) - \langle A \rangle  \,,
\end{align}
where $T$ is a suitable time longer than the longest orbital period $t$, yet short compared to the perturbation timescale $t/\varepsilon$.  Equation (\ref{eq2:avfreeeq}) can be integrated with respect to $t$ (holding $\theta$ fixed), with the constant of integration determined by requiring that $Y_\alpha$ be average-free.
Taylor expanding Eq.\ (\ref{eq2:avfreeeq}) with respect to $\varepsilon$, we obtain
\begin{equation}
Y_\alpha^{(0)} (t) =  {\cal AF} \int_0^t  {\cal AF} \left (Q^{(0)}_\alpha (t') \right ) dt' + O(\varepsilon) \,,
\label{eq:Ydef}
\end{equation}
where $Q^{(0)}_\alpha \equiv Q_\alpha (\tilde{X}_\beta, t)$.
Taylor expanding Eq.\ (\ref{eq2:aveq}) and substituting for $Y_\alpha^{(0)}$, we obtain, to second order in $\varepsilon$,
\begin{eqnarray}
\frac{d\tilde{X}_\alpha}{dt} &=& \varepsilon \left\langle Q_\alpha^{(0)} + \varepsilon Q_{\alpha , \beta} ^{(0)} Y_\beta^{(0)} \right\rangle 
\nonumber \\
&=&
\varepsilon \left\langle Q_\alpha^{(0)} \right\rangle 
 + \varepsilon^2 \left\langle {\cal AF} \left (Q_{\alpha,\beta}^{(0)} \right) \int_0^t {\cal AF}\left (Q_{\beta}^{(0)} \right )dt' \right\rangle 
 \nonumber
 \\
&& \quad
+O(\varepsilon^3)\,,
\label{eq2:dXdtfinal}
\end{eqnarray}
where the subscript $,\beta$ denotes $\partial/\partial \tilde{X}_\beta$  (we sum over repeated indices), and where we have converted from $\theta$ back to $t$.   We call the second-order corrections of order $\varepsilon^2$ in Eq.\ (\ref{eq2:dXdtfinal}) ``feedback'' effects, because they result from feeding the periodic perturbations of the elements back into the Lagrange planetary equations, and averaging again.  As the summation includes all the orbit elements, there will be feedback effects from both the inner and the outer elements.

In order to apply the two-timescale method to hierarchical triples, we must deal with the fact that the short timescale is actually two orbital timescales, with one long compared to the other, though still short compared to the perturbation timescale.  This is handled by a method that is frequently called the ``secular approximation''.    The functions to be averaged consist of a sum of products of functions of the form $A(t) \times M(t)$ where $A(t)$ is periodic on the inner orbital timescale and $M(t)$ is periodic on the outer orbital timescale.  One then  takes the integral over the time $T$, where $T$ is assumed to be some number of outer orbital periods $P_2$, and divides it into a sequence of subintervals of size $P_1$, the inner orbital period. Within each subinterval $q$, one expands the slowly varying function $M(t) = M(t_q) + (t-t_q) \dot{M}_q + \dots$, integrates over the subinterval, and then sums over all the subintervals, converting sums of $M_q$ back into integrals of $M(t)$ over the time $T$ (see Appendix B of \cite{2021PhRvD.103f3003W} for details).  The time integral that appears in Eq.\ (\ref{eq2:dXdtfinal}) actually produces two terms, a "dominant" (DOM) term, of order $P_2/P_1$ larger than a second, subdominant (SUB) term: this is essentially an example of the chain rule for integrals, whereby, for instance, $\int^t \sin \omega_1 t \sin \omega_2 t \,dt$, with $\omega_2 \ll \omega_1$ gives a result proportional to $\sin \omega_1 t \cos \omega_2 t - (\omega_1/\omega_2) \cos \omega_1 t \sin \omega_2 t$.

We must also take account of the fact that we are computing time averages of quantities that are functions of the orbital angles or ``anomalies'', $f$ (or $u$) for the inner orbit and $F$ for the outer orbit.  
The relations between these anomalies and time contain their own PN and multipole corrections, as seen in Eqs.\ (\ref{eq:dfdt}) and   (\ref{eq:dudt1}).

How these matters are taken into account is detailed in \cite{2021PhRvD.103f3003W,2024PhRvD.110h3022C,2025PhRvD.111h3052C}.

For practical implementation, the bottom line is as follows:  for each $Q_\alpha$ on the right-hand side of  the Lagrange planetary equations, we construct
\begin{equation}
\hat{Q}_\alpha^{(0)} \equiv  {Q}_\alpha^{(0)} \left (\frac{dt}{du} \right )^{(0)}_K \left (\frac{dt}{dF} 
\right )^{(0)}_K \,,
\label{eq:Qhat}
\end{equation}
where the superscript $(0)$ denotes that the orbit elements within the expression are  
assumed to be the orbit-averaged elements.  Then, through second order in perturbation theory, there  are three types of contribution to the equation for the evolution of the averaged elements.  The first is the direct, first-order average of the Q's themselves, holding the orbit elements fixed:
 \begin{equation}
\left (\frac{dX_\alpha}{dt} \right )_{0} =\varepsilon \frac{\tilde{n}}{2\pi} \frac{\tilde{N}}{2\pi} \int_0^{2\pi} \int_0^{2\pi} \widehat{Q}^{(0)}_\alpha   du\, dF \,,
\label{eq:key1}
\end{equation}
where $\tilde{n} = (Gm/\tilde{a}^3)^{1/2}$ and $\tilde{N} = (GM/\tilde{A}^3)^{1/2}$, and tildes denote the orbit averaged elements. At second order ($O(\varepsilon^2)$), we have the dominant and subdominant ``feedback'' terms, given by
\begin{widetext}
\begin{align}
\left (\frac{dX_\alpha}{dt} \right )_{\rm DOM} &= \varepsilon^2 \frac{\bar{N}}{2\pi} \int_0^{2\pi}  \left \{ \left [\frac{\bar{n}}{2\pi} \int_0^{2\pi}  \widehat{Q}_{\alpha , \beta}^{(0)} du -  \frac{dt}{dF} \left \langle {Q}_{\alpha , \beta}^{(0)} \right \rangle   \right ]
\int_0^F \left [\frac{\bar{n}}{2\pi} \int_0^{2\pi}  \widehat{Q}_{ \beta}^{(0)} du - \frac{dt}{dF'} \left \langle {Q}_{ \beta}^{(0)} \right \rangle   \right ] dF' \right \} dF \,,
\nonumber \\
\left (\frac{dX_\alpha}{dt} \right )_{\rm SUB} &=   \varepsilon^2 \frac{\bar{n}}{2\pi}\frac{\bar{N}}{2\pi}
\int_0^{2\pi}  \left \{\int_0^{2\pi} \left [ \widehat{Q}_{\alpha , \beta}^{(0)} -  \frac{\bar{n}}{2\pi}  \frac{dt}{du} \int_0^{2\pi}  \widehat{Q}_{\alpha , \beta}^{(0)} du' \right ] du
\int_0^u \left [ \widehat{Q}_{ \beta}^{(0)}  - \frac{\bar{n}}{2\pi} \frac{dt}{du'}  \int_0^{2\pi}  \widehat{Q}_{\beta}^{(0)} du'' \right ] du' 
\right \}   \frac{dF}{dt}  dF \,,
\label{eq:key3}
\end{align}
where
\begin{align}
 \left \langle {Q}_{\alpha , \beta}^{(0)} \right \rangle & =  \frac{\bar{n}}{2\pi}\frac{\bar{N}}{2\pi}  \int_0^{2\pi}  \int_0^{2\pi}  
 \widehat{Q}_{\alpha , \beta}^{(0)} du dF \,,
 \nonumber \\
\left \langle {Q}_{ \beta}^{(0)} \right \rangle  & =  \frac{\bar{n}}{2\pi}\frac{\bar{N}}{2\pi}  \int_0^{2\pi}  \int_0^{2\pi} 
 \widehat{Q}_{\beta}^{(0)} du dF \,.
\end{align}
Finally, we have $O(\varepsilon^2)$ terms arising from the inner and outer time conversions:
\begin{align}
\left (\frac{dX_\alpha}{dt} \right )_{\rm ConvIn} &= \varepsilon^2 \frac{\tilde{n}}{2\pi} \frac{\tilde{N}}{2\pi} \int_0^{2\pi} \int_0^{2\pi} \widehat{Q}^{(0)}_\alpha 
{\cal AF} \left [\frac{dt}{du} \left ( \frac{(1-\tilde{e} \cos u)}{\sqrt{1-\tilde{e}^2}} {Q}^{(0)}_\varpi + \frac{\sin u}{1-\tilde{e}^2} {Q}^{(0)}_e \right ) \right ] du dF - \frac{\varepsilon^2}{\tilde{n}}\langle {Q}^{(0)}_\alpha \rangle \langle \sin u {Q}^{(0)}_e \rangle \,,
\nonumber \\
\left (\frac{dX_\alpha}{dt} \right )_{\rm ConvOut} &= \varepsilon^2  \frac{\tilde{n}}{2\pi} \frac{\tilde{N}}{2\pi} \int_0^{2\pi} \int_0^{2\pi} \widehat{Q}^{(0)}_\alpha 
{\cal AF} \left [ \frac{dt}{dF} {Q}^{(0)}_{\varpi_3} \right ] du dF
- \varepsilon^2  \frac{\sqrt{1-\tilde{E}^2}}{\tilde{N}}  \langle {Q}^{(0)}_\alpha \rangle 
\left \langle \frac{\sin F (2 + \tilde{E} \cos F)}{(1+\tilde{E} \cos F)^2} Q_E^{(0)} \right \rangle \,,
\label{eq:key2}
\end{align}
where, in Eqs.\ (\ref{eq:key3}) and  (\ref{eq:key2}), $dt/du$ and $dt/dF$ denote the Keplerian expressions.  Note that the presence or absence of ``hats'' on the $Q$'s in Eqs.\ (\ref{eq:key3}) and  (\ref{eq:key2}) is purposeful.

\end{widetext}

\medskip
\section{Expectations and implementation}
\label{sec:expectations}

In this section we describe the contributions to be expected at various orders for the secular evolution equations.  We focus on the evolution of the inner orbit elements.  The detailed formulae, many of which are long, are displayed in Appendix \ref{app:results}.  

In order to see what contributions we expect from first and  second-order perturbations, it is useful to express the Lagrange planetary equations in terms of a dimensionless time $\tau$ given by 
\begin{equation}
\tau \equiv  \frac{t}{P_{\rm Kin}} = \frac{\tilde{n} t}{2\pi}  \,.
\end{equation}
Then, from Eqs.\ (\ref{eq2:lagrange}), it is straightforward to show that the rates of change of inner and outer orbit elements at the leading, Newtonian quadrupole order scale according to
\begin{align}
\frac{dX_{\alpha,{\rm in}}}{d\tau} &\sim \alpha \epsilon^3 \,,
\nonumber \\
\frac{dX_{\alpha,{\rm out}}}{d\tau} &\sim \alpha \beta \epsilon^3 \,,
\end{align}
where $\alpha = m_3/m$ and $\epsilon = a/A$. 
For the specific dimensionful orbit elements $p$ and $P$ (or $a$ and $A$) $X_\alpha$ denotes the logarithm of the element.   The rates of change at the leading 1PN order scale according to
\begin{align}
\frac{dX_{\alpha,{\rm in}}}{d\tau} &\sim \delta_1 \,,
\nonumber \\
\frac{dX_{\alpha,{\rm out}}}{d\tau} &\sim (\tilde{N}/\tilde{n} ) \delta_2 \,.
\end{align}

There are four fundamental small parameters in the problem.  The first is the amplitude of the quadrupole perturbations, given by $A_Q = \alpha \epsilon^3$.   The second is $\epsilon$ itself, which describes the scaling of the various multipolar contributions, and is small according to the hierarchical assumption.   The others are the two PN parameters $\delta_1$ and $\delta_2$


The parameter $\beta = \sin \iota_3 / \sin \iota$ can be expressed to lowest PN order by
\begin{equation}
\beta \approx \eta \frac{\sqrt{1+\alpha}}{\alpha} \epsilon^{1/2} \left ( \frac{1-e^2}{1-E^2} \right )^{1/2} \,,
\end{equation}
(see Eq.\ (\ref{eq:beta}) for the expression to PN-cross term order). It is not a perturbative parameter, and indeed can be large or small depending on the system.

At first order in perturbation theory, the Newtonian quadrupole accelerations $a_Q^j$ and $A_Q^j$ give
\begin{widetext}
\begin{align}
\frac{da}{d\tau} & = 0 \,,
\nonumber \\
\frac{de}{d\tau} & = \frac{15 \pi}{2} \alpha \epsilon^3  \frac{e(1-e^2)^{1/2}}{(1-E^2)^{3/2}} \sin^2 z \sin \omega \cos \omega \,,
\nonumber \\
\frac{d \iota}{d\tau} &= - \frac{15 \pi}{2} \alpha \epsilon^3  \frac{e^2}{(1-e^2)^{1/2}(1-E^2)^{3/2}} \sin z \cos z  \sin \omega \cos \omega \,,
\nonumber \\
\frac{d\Omega}{d\tau} &= - \frac{3\pi}{2}  \alpha \epsilon^3 \frac{1}{(1-e^2)^{1/2}(1-E^2)^{3/2}} \frac{\sin z \cos z}{\sin \iota} \left (1+4e^2 - 5e^2 \cos^2 \omega \right ) \,,
\nonumber \\
\frac{d\varpi}{d\tau} &= \frac{3\pi}{2}  \alpha \epsilon^3 \frac{(1-e^2)^{1/2}}{(1-E^2)^{3/2}} \left [ 1- \sin^2 z \left ( 4 - 5 \cos^2 \omega \right ) \right ] \,,
\nonumber \\
\frac{dA}{d\tau} &= \frac{dE}{d\tau}  = 0 \,,
\nonumber \\
\frac{d\iota_3}{d\tau} &= - \frac{15 \pi}{2} \eta (1+\alpha)^{1/2}  \epsilon^{7/2}  \frac{e^2}{(1-E^2)^{2}}  \sin z  \sin \omega \cos \omega \,,
\nonumber \\
\frac{d\varpi_3}{d\tau} &= \frac{3\pi}{4}   \eta (1+\alpha)^{1/2}  \epsilon^{7/2} \frac{1}{(1-E^2)^{2}} \left [ 2+3e^2 - 3\sin^2 z \left (1+4e^2 -5e^2 \cos^2 \omega \right ) \right ] \,,
\label{eq2:quadrupole}
\end{align}
\end{widetext}
where we have dropped the ``tildes'' on all the orbit-averaged elements.
The pure PN terms $a_{\rm PN}^j$ and $A_{\rm PN}^j$  affect only the pericenters, giving
\begin{align}
\frac{d\varpi}{d\tau} & = 6\pi \delta_1 \,,
\nonumber \\
\frac{d\varpi_3}{d\tau} & = 6\pi (\tilde{N}/\tilde{n} )\delta_2 \,.
\end{align}

It is then straightforward to go down the list of PN cross terms in the equations of motion (\ref{eq:EOMcross}) and estimate the expected amplitudes for perturbations of the inner orbit, as listed in Table \ref{tab:table1}.  What is less obvious is the fact that the perturbations from $a_{C1}^j$, $a_{C2}^j$, and $a_{C3}^j$ average to zero.
The average of the perturbation $a_{C4}^j$ yields
\begin{align}
\frac{d\Omega}{d\tau} &= \pi \alpha \epsilon^2 \left ( \delta_1 \delta_2 \right )^{1/2} \frac{(1-e^2)^{1/2}}{(1-E^2)^{1/2}} \frac{\sin z}{\sin \iota} (4 - \alpha_3) \,,
\nonumber \\
\frac{d\omega}{d\tau} &=- \pi \alpha \epsilon^2 \left ( \delta_1 \delta_2 \right )^{1/2} \frac{(1-e^2)^{1/2}}{(1-E^2)^{1/2}} \frac{\sin \iota_3}{\sin \iota} (4 - \alpha_3) \,.
\label{eq:deSitter}
\end{align}
In the context of the Earth-Moon system in the field of the Sun, $d\Omega/d\tau$ is known as the de Sitter precession of the lunar node, first calculated by de Sitter in 1916 \cite{1916MNRAS..77..155D}.  For the Earth-Moon system, $\alpha_3 \approx 1$ and $\iota_3 \approx 0$, and $\iota \approx z$ is the inclination of the lunar orbit relative to the ecliptic.  The de Sitter precession can also be obtained by regarding the Earth-Moon orbital angular momentum vector as a ``spin'' and calculating its ``geodetic precession'' in the field of the distant Sun (see Secs.\ 9.1.1 and 9.2 of \cite{tegp2}).

At second order, the expected amplitudes for the ``feedback'' and time conversion terms are also simple to estimate.  However, because the $Q_\alpha^{\rm PN}$ for the inner (outer) orbit depend {\em only} on the elements of the inner (outer) orbit, a close examination of the integrals in Eqs.\ (\ref{eq:key3}) reveals that the dominant term from inner orbit feedback, $Q_{{\rm in,in}}^{\rm (PN} \int^t Q^{\rm quad)}_{\rm in}$ [DOM], vanishes identically (note the symmetric combination involving PN and ``quad''), and that the subdominant term involving  feedback of outer PN effects, 
$Q_{{\rm in,out}}^{\rm quad} \int^t Q^{\rm PN}_{\rm out}$ [SUB] also vanishes identically.  
In addition the dominant term from outer quadrupole feedback, $Q_{{\rm in,out}}^{\rm PN} \int^t Q^{\rm quad}_{\rm out}$ [DOM], vanishes for all the elements {\em except} $\dot{\omega}$.
 
\begin{table}[t]
\caption{List of perturbative effects}
\medskip
\begin{tabular}{l@{\hskip 1 cm}l@{\hskip 0.5cm}l}
\hline
\vspace{-0.3cm}\\
Contribution&Amplitude&Comments\\
\vspace{-0.3cm}\\
\hline  
\vspace{-0.3cm}\\
\multicolumn{2}{l}{\em First-order, cross terms in the EOM \hfill}\\
$a_{C1}^j$ , $a_{C2}^j$ , $a_{C3}^j$ &0\\
$a_{C4}^j$ & $\alpha \epsilon^2 (\delta_1 \delta_2)^{1/2}$&de Sitter\\
$a_{C5}^j +a_{C6}^j$&$\alpha \epsilon^3 \delta_1 $\\
$a_{C7}^j$ & $\alpha \epsilon^3 \Delta (\delta_1 \delta_2)^{1/2}$&\\
$a_{C8}^j +a_{C9}^j$&$\alpha \epsilon^3 \delta_2$ \\
\vspace{-0.3cm}\\
\hline
\vspace{-0.3cm}\\
\multicolumn{2}{l}{\em Second-order feedback}\\
$Q_{{\rm in,in}}^{\rm (PN} \int^t Q^{\rm quad)}_{\rm in}$ [DOM]&0\\
$Q_{{\rm in,in}}^{\rm (PN} \int^t Q^{\rm quad)}_{\rm in}$ [SUB]&$\alpha \epsilon^3 \delta_1$\\
$Q_{{\rm in,out}}^{\rm quad} \int^t Q^{\rm PN}_{\rm out}$ [DOM]&$\alpha\epsilon^{3} \delta_2$\\
$Q_{{\rm in,out}}^{\rm quad} \int^t Q^{\rm PN}_{\rm out}$ [SUB]&0\\
$Q_{{\rm in,out}}^{\rm PN} \int^t Q^{\rm quad}_{\rm out}$ [DOM]&$\eta \epsilon^2 \delta_1$&$\dot{\omega}$ only\\
$Q_{{\rm in,out}}^{\rm PN} \int^t Q^{\rm quad}_{\rm out}$ [SUB]&$\eta \epsilon^3  (\delta_1 \delta_2)^{1/2}$ \\

\vspace{-0.3cm}\\
\hline
\vspace{-0.3cm}\\
\multicolumn{2}{l}{\em Second-order time conversion}\\
$Q_{\rm in}^{\rm (PN}  (dt/du)^{\rm quad)}$&$\alpha \epsilon^{3} \delta_1$\\
$Q_{\rm in}^{\rm PN}  (dt/dF)^{\rm quad}$&$\eta \epsilon^2 \delta_1$\\
$Q_{\rm in}^{\rm quad}  (dt/dF)^{\rm PN}$&$\alpha \epsilon^{3} \delta_2$\\
\vspace{-0.3cm}\\
\hline
\end{tabular}
\label{tab:table1}
\end{table}
Additional contributions to $d\omega/d\tau$ arise from the appearance of the parameter $\beta$ in the construction $\dot{\omega} = \dot{\varpi} - \cos \iota \, \dot{\Omega} = \dot{\varpi} - (\beta + \cos z) \csc z (\sin \iota \dot{\Omega})$ (see Eqs.\ (\ref{eq2:lagrange})).   Since $\beta \sim (\eta/m_3) \sqrt{mM} \epsilon^{1/2}$, it will convert terms with amplitude $\alpha \epsilon^3 \delta_1$ into terms with amplitude $\eta \epsilon^3 (\delta_1 \delta_2
)^{1/2}$, combining with contributions to $d\omega/d\tau$ from the subdominant terms $Q_{{\rm in,out}}^{\rm PN} \int^t Q^{\rm quad}_{\rm out}$.

If we had included feedback and time conversion terms arising from octupolar perturbations, each of the non-zero coefficients in Table \ref{tab:table1} would be multiplied by $\Delta \epsilon$.  These would then be combined with first-order terms from further expansions of the equations of motion, also involving the parameter $\Delta$.  Apart from the first-order term from the average of $a_{C7}^j$, which has no counterpart at second order, we ignore all such ``octupole'' generated terms. 

As a result, the various first-order, second-order feedback and time-conversion contributions combine into five sets of contributions with amplitudes $\alpha \epsilon^3 \delta_1$, $\alpha \epsilon^3 \delta_2$, $\eta \epsilon^2 \delta_1$, $\eta \epsilon^3 (\delta_1 \delta_2)^{1/2}$ and $\alpha \epsilon^3 \Delta (\delta_1 \delta_2)^{1/2}$.  Calculation of the secular evolutions is straightforward by direct application of Eqs.\ (\ref{eq:Qhat}) - (\ref{eq:key2}), with the aid of algebraic software such as Maple or Mathematica.  The specific expressions are displayed in Appendix \ref{app:results}.  

\section{Discussion}
\label{sec:discussion}

We have calculated the leading effects of post-Newtonian/quadrupole cross terms in the evolution of hierarchical triple systems.  The results, listed in Appendix \ref{app:results} are express in terms of $dX_\alpha/d\tau$, where $\tau =\tilde{n}t/2\pi$.  The expressions are dimensionless (apart from the equations for $da/d\tau$, which are proportional to $a$).  They are in a format that can readily be encoded for numerical integration; they use notation that is the same as that used in our work on the Newtonian evolutions at high multipole order.  Table \ref{tab:table2} provides a guide to the specific equations in our various papers for each of the effects calculated in our two-timescale approach.

\subsection{Other work on relativistic effects in hierarchical triples}

The first attempt to address PN effects beyond the two-body pericenter precessions may have been Naoz {\em et al.} \cite{2013ApJ...773..187N}, who expanded the PN three-body Hamiltonian, and identified a secular ``interaction term''.  This was followed by our own crude attempt using the LPE \cite{2014PhRvD..89d4043W}.

Lim and Rodriguez \cite{2020PhRvD.102f4033L} (LR) employed a two-timescale approach to investigate PN cross terms in the evolution of hierarchical triples, including direct contributions from the expanded three-body equations of motion, as well as second-order feedback and time conversion contributions.  Like us, they worked directly with the Lagrange Planetary Equations for osculating orbit elements.  Their results are  displayed in the Appendix of \cite{2020PhRvD.102f4033L}; note that LR worked in the limit $m_3 \gg m$ ($\alpha_3 \approx 1$).  Section 1 of LR's appendix displays terms arising from the first order average of the equations of motion. We are in agreement with their ``pN-quadrupole terms'', (LR Eqs.\ (A2) - (A46)), corresponding to our averages of $a_{C4}^j$ (de Sitter precession, Eq.\ (\ref{eq:deSitter})) and $a_{C5}^j + a_{C6}^j$, and with their so-called ``pN-octupole terms'', (LR Eqs.\ (A7) - (A11)), corresponding to our averages of $a_{C7}^j$ and $a_{C8}^j + a_{C9}^j$, apart from a possible overall sign difference in $d\Omega/dt$.   
In Sec.\ 2 of their Appendix, LR display the results of inner and outer orbit time conversion.  While they include the PN and quadrupole corrections to $dt/df$ and $dt/dF$ as in Eqs.\ (\ref{eq:dfdt}), and incorporate relevant corrections to the inner and outer orbital periods, they appear to miss a ``feedback'' type correction to the orbital periods arising from derivatives of $dt/df$ and $dt/dF$ with respect to the orbit elements (see Eq.\ (30) and the discussion that follows in \cite{2024PhRvD.110h3022C}).  In Sec.\ 3, LR discuss second-order feedback of PN perturbations into the quadrupolar terms, and in Sec.\ 4, they discuss  second-order feedback of quadrupolar perturbations into the PN terms.  In both sections, they work out only the {\em dominant} contributions.  They  correctly conclude that $Q_{{\rm in,in}}^{\rm quad} \int^t Q^{\rm PN}_{\rm in} {\rm [DOM]} = 0$, and obtain terms scaling as $\alpha \epsilon \delta_2$ for  $Q_{{\rm in,out}}^{\rm quad} \int^t Q^{\rm PN}_{\rm out} {\rm [DOM]}$ (LR Eqs.\ (A47) - (A51)).   On the other hand, they obtain a contribution from $Q_{{\rm in,in}}^{\rm PN} \int^t Q^{\rm quad}_{\rm in} {\rm [DOM]}$ (LR Eq.\ (A59)), which we argue should also be strictly zero (see Table \ref{tab:table1}).  Finally they show that $Q_{{\rm in,out}}^{\rm PN} \int^t Q^{\rm quad}_{\rm out} {\rm [DOM]}$ contributes only to $d\omega/d\tau$, with a scaling of $\eta \epsilon^2 \delta_1$ (Eq.\ (A58)), consistent with our finding (see Table \ref{tab:table1}).   Unfortunately they miss the crucial {\em subdominant} terms, which notably contribute to the PN-quadrupole terms that scale as $\alpha \epsilon^3 \delta_1$.

\begin{widetext}
\begin{center}
\begin{table}[t]
\caption{Guide to secular evolution equations from the two-timescale approach}
\medskip
\begin{tabular}{l@{\hskip 1 cm}l@{\hskip 0.5cm}c@{\hskip 0.5cm}l@{\hskip 0.5cm}c}
\hline
\vspace{-0.3cm}\\
Contribution&Amplitude\footnote{For the outer orbit, multiply the Newtonian first and second-order amplitudes by $\beta$.}&Reference&Eq.\ no.&Orbits\\
\vspace{-0.3cm}\\
\hline  
\vspace{-0.3cm}\\
\multicolumn{3}{l}{\em First-order Newtonian perturbations}\\
Quadrupole&$\alpha \epsilon^3$&\cite{2017PhRvD..96b3017W}&(2.25)&Inner \& outer\\
Octupole&$\alpha\Delta\epsilon^4$&\cite{2017PhRvD..96b3017W}&(2.27)&Inner \& outer\\
Hexadecapole&$\alpha(1-3\eta)\epsilon^5$&\cite{2017PhRvD..96b3017W}&(2.28)&Inner \& outer\\
Dotriacontapole&$\alpha\Delta(1-2\eta)\epsilon^6$&\cite{2024PhRvD.110h3022C}&(A.5)&Inner \& outer\\
\vspace{-0.3cm}\\
\hline
\vspace{-0.3cm}\\
\multicolumn{3}{l}{\em Second-order Newtonian perturbations}\\
Inner quad feedback [DOM]&$\alpha^2 (1+\alpha)^{-1/2} \epsilon^{9/2}$
&\cite{2024PhRvD.110h3022C}&(A8),(A10)&Inner \& outer\\
Outer quad feedback [DOM] \&&$\alpha \eta \epsilon^5$
&\cite{2024PhRvD.110h3022C}&(A9),(A10)&Inner \& outer\\
\, Outer time conversion&\\
Inner quad feedback [SUB] \&&$\alpha^2 \epsilon^6$&\cite{2024PhRvD.110h3022C}&(A.13)&Inner \& outer\\
\, Inner time conversion&\\
Inner quad-oct feedback [DOM]&$\alpha^2 (1+\alpha)^{-1/2}  \Delta \epsilon^{11/2}$
&\cite{ConwayData}&&Inner \& outer\\
Outer quad-oct feedback [DOM]&$\alpha \eta \Delta \epsilon^5$
&\cite{ConwayData}&&Inner \& outer\\
 \,\& Outer time conversion&\\
\vspace{-0.3cm}\\
\hline
\vspace{-0.3cm}\\
\multicolumn{3}{l}{\em Post-Newtonian quadrupole cross terms (this paper)}\\
$(a_{C5}^j + a_{C6}^j)$ \& Inner feedback [SUB]&$\alpha \epsilon^3 \delta_1$&&(A3)&Inner\\
\, \& Inner time conversion&\\
$(a_{C8}^j + a_{C9}^j)$ \& Outer PN feedback [DOM]&$\alpha \epsilon^3 \delta_2$&&(A5)&Inner\\
\, \& Outer time conversion&\\
Outer quad feedback [DOM]&$\eta \epsilon^2 \delta_1$&&(A7)&Inner\\
\, \& Outer time conversion&\\
Outer quad feedback [SUB]&$\eta \epsilon^3 (\delta_1 \delta_2)^{1/2}$&&(A9)&Inner\\
\, \& Outer time conversion&\\

$a_{C7}^j $ only&$\eta \epsilon^3 \Delta (\delta_1 \delta_2)^{1/2}$&&(A11)&Inner\\
\vspace{-0.3cm}\\
\hline
\end{tabular}
\label{tab:table2}
\end{table}
\end{center}
\end{widetext}

Other recent work on PN cross terms includes  Li {\em et al.} \cite{2025arXiv250108377J}, who worked in a Hamiltonian formulation of the PN three-body dynamics, carrying out a sequence of canonical transformations to effectively average over orbital timescales.    
Arakida \cite{2026arXiv260936990A,2026arXiv261014505A} considered PN cross terms both in the equations of motion and in the Hamiltonian, and compared and contrasted various results with LR, and with an ``effective field'' theory approach by Kuntz {\em et al.}  \cite{2021PhRvD.104b4016K,2023PhRvD.107d4011K}.  It is not simple to compare results from different approaches because the basic definitions of the orbit element variables used may differ: contact elements vs. osculating elements vs. elements time averaged over the inner orbit vs elements time averaged over both orbits (the variables used in our approach).

\subsection{Mercury's perihelion advance}

In 2018, we pointed out that PN cross terms would make a contribution to the perihelion advance of Mercury at the level of parts per million of the dominant PN advance \cite{2018PhRvL.120s1101W}.  While these contributions are very small, they are potentially within reach of the BepiColombo mission, a joint NASA/JAXA  project to study Mercury.  One of the many science goals of the mission is to use tracking data on two Mercury orbiters to improve measurements of the planet's perihelion advance to the part per million level.  The BepiColombo spacecraft separated into two orbiters  on December 9, 2026, and full science operations were to begin in April 2027. 

The calculation leading to that result was based on the two-timescale methods that we had developed for PN effects in binary motion  \cite{2004PhRvD..69j4021M,2017PhRvD..95f4003W}.  These methods were a definite improvement over the crude approach in our 2014 paper \cite{2014PhRvD..89d4043W}, but were not fully developed for hierarchical triples along the line of our later work \cite{2021PhRvD.103f3003W,2024PhRvD.110h3022C}.  There are undoubtedly important pieces missing from that earlier work.

Accordingly, we shall revisit that earlier prediction using the results of this paper.  The detailed equations are summarized in Appendix \ref{app:results}.  Since the perturbing planets are quite circular and are essentially coplanar with Mercury, we take the limit $E \to 0$ and $\{z, \, \iota, \, \iota_3\} \to 0$.   
Because measurements of solar system orbit elements are referred to a fixed coordinate basis, the relevant variable is $d\varpi/d\tau$, which is equal to $d\omega/d\tau + d\Omega/d\tau$ in the coplanar limit.  The only contributions that are relevant are the two that scale as $\alpha \epsilon^3 \delta_1$ and $\alpha \epsilon^3 \delta_2$ (Sections 1 and 2 of Appendix \ref{app:results}).  The others are smaller by at least a factor of 10.  The two relevant contributions are given by
\begin{align}
\frac{d\varpi^{(1)}}{d\tau} &= - 3\pi \alpha \epsilon^3 \delta_1 \left (1+\tfrac{11}{4} e^2 \right ) \,,
\nonumber \\
\frac{d\varpi^{(2)}}{d\tau} &= \frac{3\pi}{8} \alpha \epsilon^3 \delta_2 \left [ 2(13+31e^2)- 13(1+2e^2)\cos 2\omega
\right .
\nonumber \\
& \left . \qquad  -75e^2 \cos 2\omega_3 + 65 \cos(2\omega-2\omega_3) \right ] \,.
\end{align}
To estimate the size of $d\varpi^{(1)}/d\tau$, we insert the orbit elements for Mercury ($a=0.387 \, {\rm au}$, $e = 0.205$),
along with $GM_\odot/c^2 = 1.476 \, {\rm km}$.  We also sum $\alpha \epsilon^3 = (m_i/M_\odot)(a/A_i)^3$ over the planets, from Venus to Uranus, to find that 
\begin{equation}
\frac{d\varpi^{(1)}/d\tau}{d\varpi_{GR}/d\tau} \approx - 5.4 \times 10^{-7} \,.
\end{equation}
This a factor seven smaller than the estimate we made in  \cite{2018PhRvL.120s1101W} (note that the sign in front of the cross term in Eq.\ (2) of \cite{2018PhRvL.120s1101W} should be negative).  For $d\varpi^{(2)}/d\tau$ we do the same, noting that $\delta_2 \approx \epsilon \delta_1$, and including the pericenter angles for each planet taken from 
 \cite{1976asqu.book.....A}, to obtain
 \begin{equation}
\frac{d\varpi^{(2)}/d\tau}{d\varpi_{GR}/d\tau} \approx 8.2 \times 10^{-7} \,.
\end{equation}
While the results from our improved analysis are smaller than we originally claimed in  \cite{2018PhRvL.120s1101W}, they are still larger than the 2PN effects (see Table 1 of  \cite{2018PhRvL.120s1101W}), and may still be of interest as the precision of solar system measurements improves.
 
\acknowledgments

This work was supported in part by the National Science Foundation
Grant PHY 22-07681.   We are grateful for the hospitality of  the Institut d'Astrophysique de Paris where part of this work was carried out.   We thank Landen Conway for useful discussions. 

\appendix

\begin{widetext}

\section{Summary of the results}
\label{app:results}

The evolution equations for the averaged elements at these high orders are long and complicated.  In an effort to keep the expressions under control, we use the following notation:
\begin{align}
[A^\pm] &\equiv A^+ + A^- \,,
\nonumber
\\
[ (a \mp b) B^\pm ] &\equiv (a-b) B^+ +(a+b) B^- \,,
\nonumber
\\
[\pm (a \pm b) B^\pm ] &\equiv (a+b) B^+ -(a-b) B^- \,,
\end{align}
and so on; each term is a sum of the expression using the upper sign and the same expression using the lower sign.

We define a function $W_e$ which satisfies $e^2 W_e^2 - 2W_e +1 = 0$, with $W_e = 1/2$ when $e=0$: $W_e$ is given explicitly by
\begin{equation}
W_e = \frac{1}{1+\sqrt{1-e^2}} =  \frac{1-\sqrt{1-e^2}}{e^2} \,.
\end{equation}
We also define $W_E$ in the same manner, with $E$ replacing $e$.  These functions are used to eliminate large negative powers of $e$ or $E$ in the various expressions.

\subsection{Contributions scaling as $\alpha  \epsilon^3 \delta_1$}

These  contributions arise from combining the average of the direct cross terms  
$(a_{C5}^j + a_{C6}^j)$ in the equations of motion; the subdominant quadrupole-PN feedback terms
$Q^{\rm (PN}_{\rm in,in} \int Q^{\rm quad)}_{\rm in} {\rm [SUB]}$; and the inner time conversion $Q^{\rm (PN}_{\rm in} (dt/du)^{\rm quad)}$.  Note that both orders ``PN-quad'' and ``quad-PN'' contribute, as indicated by the ``symmetrizing'' parentheses.  The results are

\begin{align}
\frac{da}{d\tau} &=-  \frac{15 \pi a}{8} \alpha \epsilon^3 \delta_1 \frac{e^2}{(1-E^2)^{3/2}} {\cal F}_1 \sin 2\omega \sin^2 z \,,
\nonumber \\
\frac{de}{d\tau} &=-  \frac{3 \pi }{16} \alpha \epsilon^3 \delta_1 \frac{e (1-e^2)}{(1-E^2)^{3/2}} {\cal F}_2 \sin 2\omega \sin^2 z \,,
\nonumber \\
\frac{d\iota}{d\tau} &= -\frac{3 \pi }{8} \alpha \epsilon^3 \delta_1 \frac{e^2}{(1-E^2)^{3/2}} {\cal F}_3 \sin 2\omega \sin z \cos z \,,
\nonumber \\
\frac{d\Omega}{d\tau} &= -\frac{3 \pi }{4} \alpha \epsilon^3 \delta_1 \frac{1}{(1-E^2)^{3/2}} \frac{\sin z \cos z}{\sin \iota} \left [ {\cal F}_4  - e^2 {\cal F}_5  \cos 2\omega \right ]\,,
\nonumber \\
\frac{d\omega}{d\tau} &= - \frac{\cos z}{\sin z} \left (  \sin \iota \frac{d \Omega}{d\tau} \right )
+ \frac{\pi}{8}  \alpha \epsilon^3 \delta_1 \frac{1}{(1-E^2)^{3/2}} \left [  {\cal F}_6 (1-3 \cos^2 z)
- {\cal F}_7 \sin^2 z  \cos 2\omega \right ] \,,
\end{align}
where
\begin{align}
{\cal F}_1 &=  52-25 \eta - 2(6-7\eta)(1- e^2) W_e  \,,
\nonumber \\
{\cal F}_2 &=44-101\eta+2(202-115\eta-(36-7\eta)e^2)W_e+8W_e^2 \,,
\nonumber \\
{\cal F}_3 &=12(9-\eta)+(12(11-5\eta)+2(17-24\eta)e^2)W_e -4W_e^2 \,,
\nonumber \\
{\cal F}_4 &=2(3-4\eta) + (15+2\eta)e^2+(64-34\eta+ 5(3-4\eta)e^2)e^2W_e \,,
\nonumber \\
{\cal F}_5 &=  6(9-\eta)- (6(11-5\eta)+(17-24\eta)e^2)W_e - 2 W_e^2 \,,
\nonumber \\
{\cal F}_6 &=60 - (1-e^2)(4(12+\eta)+10(3-4\eta)e^2 W_e) \,,
\nonumber \\
{\cal F}_7 &= 75 - (1-e^2)(9(39-4\eta)+6(17-24\eta)e^2 W_e +12W_e^2 ) \,.
\end{align}

\subsection{Contributions scaling as $\alpha  \epsilon^3 \delta_2$}

These contributions involve the PN parameter $\delta_2 = GM/Pc^2$ of the outer orbit, and arise from combining
the average of the direct cross terms  $(a_{C8}^j + a_{C9}^j)$ in the equations of motion; the {\em dominant} quadrupole-PN feedback terms involving derivatives with respect to the outer orbit elements,
$Q^{\rm quad}_{\rm in,out} \int Q^{\rm PN}_{\rm out} {\rm [DOM]}$ ; and the outer time conversion $Q^{\rm quad}_{\rm in} (dt/dF)^{\rm PN}$.  Note the order ``quad-PN'' is important; terms with the order ``PN-quad'' contribute in the next subsection. The results are

\begin{align}
\frac{da}{d\tau} &= 0 \,,
\nonumber \\ \
\frac{de}{d\tau} &= -\frac{15 \pi}{16} \alpha \epsilon^3 \delta_2 \frac{e(1-e^2)^{1/2}}{(1-E^2)^{3/2}}
 \left [ 2 {\cal G}_1 \sin^2 z \sin 2\omega + {\cal G}_2 [(1\mp \cos z)^2 \sin (2\omega \pm 2\omega_3 ) ] \right ] \,,
\nonumber \\
\frac{di}{d\tau} &= \frac{3 \pi}{16} \alpha \epsilon^3 \delta_2 \frac{\sin z}{(1-e^2)^{1/2}(1-E^2)^{3/2}}
 \left [ 10 e^2  {\cal G}_1 \cos z \sin 2\omega 
\right .
\nonumber \\
& \left . \qquad
+ {\cal G}_2 \left \{2(2+3e^2) \sin 2\omega_3
 - 5 e^2 [(\cos z \mp 1)\sin (2\omega \pm 2\omega_3 ) ]  \right \} \right ] \,,
\nonumber \\
\frac{d\Omega}{d\tau} &= \frac{3 \pi}{16} \alpha \epsilon^3 \delta_2 \frac{\sin z \csc i}{(1-e^2)^{1/2}(1-E^2)^{3/2}}
\left [ 2 {\cal G}_1 \cos z (2+3e^2 - 5e^2 \cos 2\omega) 
\right .
\nonumber \\
& \left . \qquad
-{\cal G}_2 \left \{ 2(2+3e^2) \cos z \cos 2\omega_3 -5e^2 [(\cos z \mp 1) )\cos (2\omega \pm 2\omega_3 ) ]  \right \} \right ] \,,
\nonumber \\
\frac{d\omega}{d\tau} &= \frac{3 \pi}{64} \alpha \epsilon^3 \delta_2 \frac{1}{(1-e^2)^{1/2}(1-E^2)^{3/2}}
\left [ {\cal G}_3 \left ( 1-e^2 -5 \cos^2 z - 5(\sin^2 z -e^2) \cos(2\omega)\right )
\right .
\nonumber \\
& \left . \qquad
- 2{\cal G}_4 \left \{ 2(2+3e^2-5\sin^2 z) \cos 2\omega_3 - 5 [(1 \mp \cos z)(1 \mp \cos z -e^2) \cos (2\omega \pm 2\omega_3) ] \right \} \right ] \,,
\end{align}
where
\begin{align}
{\cal G}_1 &= 17- \alpha_3 +8\alpha_3^2 -(23+5\alpha_3-10\alpha_3^2)E^2 - 6(5-3\alpha_3+3\alpha_3^2) E^2 W_E \,,
\nonumber \\
{\cal G}_2 &= 2- (3-2\alpha_3)E^2 - 4(1-E^2)W_E \,,
\nonumber \\
{\cal G}_3 &= 8(2+4\alpha_3+3\alpha_3^2 )-(272-93\alpha_3+53\alpha^2)E^2 \,,
\nonumber \\
{\cal G}_4 &= 9(1-\alpha_3+\alpha_3^2)+ (5-7\alpha_3+3\alpha_3^2)E^2+ 8(1-E^2) W_E \,.
\end{align}

\subsection{Contributions scaling as $\eta \epsilon^2 \delta_1$}

These unexpected contributions do not depend on $m_3$, but instead depend on the reduced mass parameter $\eta$ of the inner binary.  They are also proportional to $\epsilon^2$, rather than $\epsilon^3$.   They arise from the {\em dominant} quadrupole-PN feedback terms involving derivatives with respect to the outer orbit elements,
$Q^{\rm PN}_{\rm in,out} \int Q^{\rm quad}_{\rm out} {\rm [DOM]}$ (contributes only to $d\omega/d\tau$); and the outer time conversion $Q^{\rm PN}_{\rm in} (dt/dF)^{\rm quad}$.  The cross terms in the equations of motion do not contribute.   Essentially these terms come from interactions between the PN terms in the inner orbit with quadrupole perturbations of the outer orbit induced by the inner orbit.  The results are
\begin{align}
\frac{da}{d\tau} &= - \frac{3\pi a }{2} \eta \epsilon^2 \delta_1 \frac{e^2(1-e^2)}{(1-E^2)^{1/2}} W_E^2 {\cal H}_1 [(1 \mp \cos z)^2 \sin (2\omega \pm 2\omega_3) ] \,,
\nonumber \\
\frac{de}{d\tau} &= - \frac{3\pi }{8} \eta \epsilon^2 \delta_1 \frac{e(1-e^2)^2}{(1-E^2)^{1/2}} W_E^2 {\cal H}_2 [(1 \mp \cos z)^2 \sin (2\omega \pm 2\omega_3) ] \,,
\nonumber \\ \frac{di}{d\tau} &= 0 \,,
\nonumber \\
\frac{d\Omega}{d\tau} &= 0 \,,
\nonumber \\
\frac{d\omega}{d\tau} &=  -\frac{3\pi }{8} \eta \epsilon^2 \delta_1 \frac{1}{(1-E^2)^{1/2}} W_E^2 \left [ 2 {\cal H}_3 \sin^2 z \cos 2\omega3 - ({\cal H}_3-2{\cal H}_4) [(1 \mp \cos z)^2 \cos (2\omega \pm 2\omega_3) ] \right ] \,,
\end{align}
where
\begin{align}
{\cal H}_1 &=  (6-7\eta-4(4-3\eta)W_e) W_e \,,
\nonumber \\
{\cal H}_2 &= 2  (14-11\eta-8(3-2\eta)W_e)  W_e\,,
\nonumber \\
{\cal H}_3 &= 15- (1-e^2)(31-7\eta-(10(2-\eta)+(2+3\eta)e^2) W_e) \,,
\nonumber \\
{\cal H}_4 &=15- (1-e^2)(10 + 9\eta +(26-25\eta) W_e - 8(3-2\eta)W_e^2) \,.
\end{align}

\subsection{Contributions scaling as $\eta \epsilon^3 (\delta_1 \delta_2)^{1/2}$}

These contributions involve the geometric mean of the PN parameters $\delta_1$ and $\delta_2$, and arise from the {\em subdominant} quadrupole-PN feedback terms involving derivatives with respect to the outer orbit elements,
$Q^{\rm PN}_{\rm in,out} \int Q^{\rm quad}_{\rm out} {\rm [SUB]}$.  The related terms $Q^{\rm quad}_{\rm in,out} \int Q^{\rm PN}_{\rm out} {\rm [SUB]}$ all vanish (see Table \ref{tab:table1}).   For the specific pericenter orbit element $\omega$, there are also contributions arising from the parameter $\beta$ in the terms that produce the leading $\alpha \epsilon^3 \delta_1$ effects: the average of the direct cross terms  $(a_{C5}^j + a_{C6}^j)$ in the equations of motion; the subdominant quadrupole-PN cross terms
$Q^{\rm (PN}_{\rm in,in} \int Q^{\rm quad)}_{\rm in}$; and the inner time conversion $Q^{\rm (PN}_{\rm in} (dt/df)^{\rm quad)}$.  The results are
\begin{align}
\frac{da}{d\tau} &= -\frac{3\pi a}{16} \eta \epsilon^3 \frac{e^2 (\delta_1 \delta_2 )^{1/2}}{(1-e^2)^{1/2}(1-E^2)^{3/2}}  \left [2  {\cal J}_1 \sin^2 z \sin 2\omega_3 + {\cal J}_2 [(1\mp \cos z)^2 \sin (2\omega_3 \pm 2\omega) ] \right ] \,,
\nonumber \\
\frac{de}{d\tau} &= -\frac{3\pi }{32} \eta \epsilon^3   \frac{ (\delta_1 \delta_2 )^{1/2} e (1-e^2)}{(1-E^2)^{3/2}} \left [2  {\cal J}_3 \sin^2 z \sin 2\omega_3 + ({\cal J}_3 +(1-e^2){\cal J}_4) [(1 \mp \cos z)^2 \sin (2\omega_3 \pm 2\omega) ] \right ] \,,
\nonumber \\
\frac{di}{d\tau} &=  0 \,,
\nonumber \\
\frac{d\Omega}{d\tau} &=  0 \,,
\nonumber \\
\frac{d\omega}{d\tau} &= \frac{3\pi }{64} \eta \epsilon^3  \frac{ (\delta_1 \delta_2 )^{1/2} }{(1-e^2)^{1/2}(1-E^2)^{3/2}}  \left [ 16 \cos z \left ( {\cal J}_5 +{\cal J}_6 \cos 2\omega \right )
+ {\cal J}_7 [\pm (1 \mp \cos z)^2 \cos (2\omega \pm 2\omega_3) ]\right ] \,,
\end{align}
where
\begin{align}
{\cal J}_1 &= 19 - 9\eta+ 6(1-\eta)e^2 - (5-3\eta)(2+3e^2) W_e \,,
\nonumber \\
{\cal J}_2 &= 29 - 11\eta + 2(3-4\eta)e^2 - \left (8(5-2\eta)+(5-7\eta)e^2 \right ) W_e +2(5-2\eta)W_e^2 \,,
\nonumber \\
{\cal J}_3 &= 1+\eta +2 \left (5-3\eta + (7-5\eta)e^2 \right ) W_e \,,
\nonumber \\
{\cal J}_4 &= 2 \left ( \eta - (5-2\eta) W_e \right ) W_e \,,
\nonumber \\
{\cal J}_5 &= 2(3-4\eta)+3(29-12\eta)e^2 + (7-16\eta)e^4 -2(5-3\eta)(7+3e^2) e^2 W_e \,,
\nonumber \\
{\cal J}_6 &= 2-8(16-5\eta)e^2-(9-20\eta)e^4 - \left ( 4-2(34-15\eta)e^2-(71-30\eta)e^4 \right )W_e \,,
\nonumber \\
{\cal J}_7 &= 2(23-11\eta)+(13+20\eta)e^2-2(2+3\eta)e^4 - \left (4(29-12\eta)-6(17-8\eta)e^2+(61-16\eta)e^4 \right ) W_e +4(5-2\eta)W_e^2 \,.
\end{align}

\subsection{Contributions scaling as $\alpha \epsilon^3 \Delta (\delta_1 \delta_2)^{1/2}$}

These contributions, also involving $(\delta_1 \delta_2)^{1/2}$ arise strictly from the cross term 
$a_{C7}^j$ in the equations of motion.  There are no second-order feedback or time conversion contributions with this scaling.  Although it is difficult to assign a clean multipolarity to cross terms because of the additional $r$ and $R$ dependence of PN corrections, these terms are of order $\Delta \epsilon$ times the deSitter terms, and thus have the ``feel'' of an octupole order contribution to the deSitter precession.  But while the leading deSitter terms affect only the angle of nodes and pericenter of the inner orbit, these terms affect all the orbit elements.  The results are:
\begin{align}
\frac{da}{d\tau} & =  \frac{3\pi a}{16} \alpha \epsilon^3 \Delta \frac{(\delta_1 \delta_2 )^{1/2} e E (1-e^2)^{1/2}}{(1-E^2)^{3/2}}  \alpha_3 \left [ [(1 \mp 10 \cos z -15\cos^2 z)(1 \mp \cos z) \sin (\omega_3 \pm \omega )] 
\right .
\nonumber \\
& \left . \qquad
+ 5 \sin^2 z \left ( 1-4(1-e^2) W_e^2 \right ) [(\cos z \mp 1) \sin (3\omega \pm \omega_3) ]\right ] \,,
\nonumber \\ 
\frac{de}{d\tau} & =  \frac{3\pi }{32} \alpha \epsilon^3 \Delta \frac{(\delta_1 \delta_2 )^{1/2} E (1-e^2)^{3/2}}{(1-E^2)^{3/2}} \left [ [{\cal K}^\pm (\cos z \mp 1) \sin (\omega \pm \omega_3) ]
\right .
\nonumber \\
& \left . \qquad 
+ 5 \alpha_3 \sin^2 z \left ( 1-4(1-e^2) W_e^2 \right ) [(\cos z \mp 1) \sin (3\omega \pm \omega_3) ]\right ] \,,
\nonumber \\
\frac{di}{d\tau} & = \frac{3\pi }{8} \alpha \epsilon^3 \Delta \frac{(\delta_1 \delta_2 )^{1/2} e E (1-e^2)^{1/2}}{(1-E^2)^{3/2}} \sin z [(8 \pm (16-9\alpha_3) \cos z - 5\alpha_3 \cos^2 z) \sin (\omega \pm \omega_3) ]  \,,
\nonumber \\
\frac{d\Omega}{d\tau} & =  \frac{3\pi }{8} \alpha \epsilon^3 \Delta \frac{(\delta_1 \delta_2 )^{1/2} e E (1-e^2)^{1/2}}{(1-E^2)^{3/2}} \sin z \csc i   [(8 - \alpha_3 \mp (32-15\alpha_3) \cos z ) \cos (\omega \pm \omega_3) ] \,,
\nonumber \\
\frac{d\omega}{d\tau} & = - \frac{\cos z \sin \iota}{\sin z} \frac{d \Omega}{d\tau}
\nonumber \\
& \quad
-\frac{3\pi }{32} \alpha \epsilon^3 \Delta \frac{(\delta_1 \delta_2 )^{1/2}  E (1-e^2)^{1/2}}{e(1-E^2)^{3/2}} \left [  [\pm \left \{ (1-2e^2){\cal K}^\pm - 16\alpha_3 e^2 (1 \pm 2\cos z) \right \} (1 \mp \cos z) \cos (\omega \pm \omega_3 )] 
\right .
\nonumber \\
& \left . \qquad 
+ 5\alpha_3 \sin^2 z \left (1-2e^2-4(1-e^2)^2 W_e^2 \right )
[(\cos z \mp 1) \cos (3\omega \pm \omega_3) ] \right ] \,,
\nonumber \\
\end{align}
where
\begin{align}
{\cal K}^\pm &= 32 -21\alpha_3 \pm  2(32 - 23 \alpha_3) \cos z - 5\alpha_3 \cos^2 z \,.
\end{align}

\end{widetext}


%

\end{document}